\documentclass[twocolumn,10pt]{article}

\usepackage[margin=1.75cm,columnsep=0.6cm]{geometry}
\usepackage{amsmath,amssymb,mathtools}
\usepackage{graphicx}
\usepackage{booktabs}
\usepackage{microtype}
\usepackage{xcolor}
\usepackage{cite}
\usepackage{authblk}
\usepackage[colorlinks=true,allcolors=blue]{hyperref}

\newcommand{\ket}[1]{\left|#1\right\rangle}
\newcommand{\bra}[1]{\left\langle#1\right|}
\newcommand{\Tr}{\operatorname{Tr}}
\newcommand{\rhos}{\rho_{\mathrm{S}}}
\newcommand{\rhoa}{\rho_{\mathrm{A}}}
\newcommand{\BellP}{\Psi_{+}}
\newcommand{\BellM}{\Psi_{-}}
\newcommand{\PhiM}{\Phi_{-}}

\title{\textbf{Limits of spin-alignment-based entanglement certification in vector-current decays}}

\author[1]{Chunyang Chen}
\author[1]{Yuhao Peng\thanks{Corresponding author. E-mail: \href{mailto:pngyuo@cug.edu.cn}{pngyuo@cug.edu.cn}; ORCID: 0009-0004-3302-9050.}}
\affil[1]{School of Mathematics and Physics, China University of Geosciences (Wuhan), Wuhan, Hubei 430074, China}
\date{}

\begin{document}

\twocolumn[
\begin{@twocolumnfalse}
\maketitle
\begin{abstract}
Spin-density tomography is now used to search for entanglement at colliders and
in engineered quantum devices, but the object inferred from two-body decay
angles is often a compressed spin-1 observable. We derive the exact tree-level
map from a massive vector source to two final fermions of arbitrary masses and
show that it is generically a rank-three Bell-state demultiplexer with channel
weights $(1,1,\mu)$. Here $\mu$ is the longitudinal-to-transverse current
weight, with the exact formula $\mu=(m_1+m_2)/M_V$; for equal masses this
reduces to $2m_f/M_V$. Every spin-summed decay angular
distribution depends only on the symmetric part $\rhos$ of the spin-1 density
matrix. The antisymmetric spin-orientation part $\rhoa$ is invisible to that
entire data set, yet it can change two-fermion concurrence. While special
rank-1 alignment states force $\rhoa=0$ and allow certification, spin-alignment
data are not in general sufficient to certify entanglement. We formalize this
via the extremal concurrences $C_{\min}(S,\mu)$ and $C_{\max}(S,\mu)$ over the
positive-semidefinite alignment fibre $\mathcal{F}(S)$ and give an exact
three-parameter positive-partial-transpose (PPT) feasibility test. We exhibit
both an explicit continuous family at $\mu=0.9$ (separable vs.\ entangled with
concurrence $0.3109(1)$) and a tree-level QED realization in polarized
$e^-(P_L)e^+\to V\gamma$. Finally, we show that a minimal three-setting
single-spin completion closes the gap with lower bias than full nine-setting
tomography.

\vspace{0.5em}
\end{abstract}
\vspace{1.0em}
\end{@twocolumnfalse}
]

\section{Introduction}

Entanglement, the nonclassical correlation identified in the early foundations
of quantum mechanics \cite{einstein1935,schrodinger1935,bell1964}, is inferred
rather than directly observed in an unstable many-particle system: one
reconstructs a density matrix from decay products and then applies a
separability criterion \cite{horodecki2009}. The strategy underlies the observation
of entangled top-quark pairs at ATLAS and CMS
\cite{afik2021,atlas2024,cms2024,cmsprd2024}, proposed tests with electroweak
bosons, tau leptons, and heavy quarks
\cite{barr2024,aguilar2023,bernal2025,fabbrichesi2023,ehataht2024,fabbmarzola2024,afikbottom2025,fucilla2026},
and recent measurements of baryon-pair spin correlations
\cite{besiii2019,star2026}. Quantum-information analyses of the same collision
data include spin-correlation reconstruction and Standard Model effective
field theory (SMEFT) tomography
\cite{afik2022,severi2022}. It is also the natural language for engineered
qutrit-to-qubit sources.

A recurring compression occurs for spin-one particles. The full spin-1
density matrix has eight real parameters. Spin-alignment analyses, however,
usually report a smaller set of helicity fractions and azimuthal coherences;
the three parameters $\lambda_\theta,\lambda_\phi,\lambda_{\theta\phi}$ are a
standard example in dilepton studies
\cite{jacobwick1959,liangwang2005,starjpsi2026}. More complete angular reconstructions use all eight independent generalized
polarization coefficients \cite{martens2018,ashby2023} and, in multistage
decays, can fail through rank truncation, off-shell effects, or positivity
\cite{grossi2024,aoude2023,sullivan2024,delgratta2026}. Related work
reconstructs production matrices directly \cite{aoude2022,aoude2023}, studies
parity violation and beam-polarization effects on fermion-pair entanglement
\cite{du2025,guo2026}, interprets high-energy decays as weak quantum
measurements \cite{barr2026}, or extends the programme to mixed-dimensional
final states \cite{qubitqutrit2026}. Those are important limitations of
realistic analyses.

Here we identify a different limitation that survives perfect angular
resolution: a spin-summed decay distribution cannot determine the
antisymmetric part of a spin-1 density matrix. Physically, this part is the
vector spin orientation, distinct from the symmetric tensor alignment that
controls a conventional two-body angular pattern \cite{vectorpolar2025,
spin1context2025,barr2023}. The distinction does not
affect the legitimacy of alignment measurements. It does affect a stronger
inference sometimes attached to them: whether the two fermions emerging from
the source are entangled. The distinction also complements studies of
postdecay top systems and collisions with controlled initial spin
\cite{aguilarpost2023,han2024,dong2024,cheng2025,fang2026}.

We derive the exact vector-current map at tree level. In a suitable final-spin
basis it sends the three Cartesian qutrit states to three orthogonal Bell
channels, with singular-value weights $(1,1,\mu)$. We then prove that all
spin-summed angular data depend only on $\rhos=(\rho+\rho^{T})/2$. An explicit
pair of admissible qutrit states with identical $\rhos$ gives one separable and
one entangled fermion pair, with entanglement negativity
$\mathcal N=0.0759$ and concurrence $\mathcal C=0.3109$ for the
entangled-output benchmark. Full spin-resolved pair tomography resolves the ambiguity; in an
idealized realization the benchmark states require about
$1.6\times10^2$ selected pairs for hypothesis discrimination and
$9\times10^3$ pairs for unconstrained tomography.

The result fixes the exact boundary between a valid spin-alignment measurement
and an entanglement certificate. The event counts below quantify the
information cost of completing this inference with spin-resolved data.

\begin{table*}[t]
 \centering
 \caption{Position relative to the closest quantum-information and collider-tomography programmes.}
 \label{tab:position}
 \begin{tabular}{p{0.20\textwidth}p{0.32\textwidth}p{0.39\textwidth}}
  \toprule
  setting & established question & distinct result here\\
  \midrule
  lepton/weak tomography \cite{martens2018,ashby2023,barr2026} &
  angular reconstruction and weak-value decay maps &
  exact alignment-fibre bounds $C_{\min}(S,\mu), C_{\max}(S,\mu)$\\
  parity violation / beam polarization \cite{du2025,guo2026} &
  $P$-odd disentanglement and $e^+e^-$ beam control &
  separability ambiguity at fixed $\rhos$ in $V$-current decays\\
  top pairs / dibosons \cite{afik2021,fabbrichesi2023,barr2024} &
  two-qubit / two-qutrit correlations &
  exact null space of the spin-summed measurement map\\
  angular tomography \cite{grossi2024,sullivan2024} &
  perturbative/acceptance completeness &
  symmetry incompleteness even with perfect angles\\
  \bottomrule
 \end{tabular}
\end{table*}

\section{Exact vector-current spin map}

Consider a vector particle $V$ of mass $M$ at rest,
$V\to f_1(p)\bar f_2(q)$, with final masses $m_1,m_2$. Let
\begin{equation}
 \begin{aligned}
 E_1&=\frac{M^2+m_1^2-m_2^2}{2M},\qquad
 E_2=M-E_1,\\
 |{\bf p}|&=\sqrt{E_1^2-m_1^2},\\
 A_T&=\frac{\sqrt{(E_1+m_1)(E_2+m_2)}
 +\sqrt{(E_1-m_1)(E_2-m_2)}}{2},\\
 A_L&=\frac{\sqrt{(E_1+m_1)(E_2+m_2)}
 -\sqrt{(E_1-m_1)(E_2-m_2)}}{2},\\
 \mu&=\frac{A_L}{A_T}\in[0,1].
 \end{aligned}
\label{eq:mu}
\end{equation}
The spinor square roots combine to the exact identity
\begin{equation}
 \boxed{\mu=\frac{m_1+m_2}{M}}.
 \label{eq:mu-sum}
\end{equation}
Thus the longitudinal channel depends only on the total final mass.  In
particular, the weight is invariant under a transfer of mass between the two
fermions as long as their sum is fixed. Choose the $z$ axis along the fermion
momentum. The three physical
polarization vectors are $\epsilon_x$, $\epsilon_y$, and $\epsilon_z$, where
$z$ is longitudinal. We use the spin basis
\begin{align}
 \ket{\BellP}&=\frac{\ket{\uparrow\downarrow}+\ket{\downarrow\uparrow}}{\sqrt2},
 \notag\\
 \ket{\BellM}&=\frac{-i(\ket{\uparrow\downarrow}-\ket{\downarrow\uparrow})}
 {\sqrt2},\\
 \ket{\PhiM}&=\frac{\ket{\uparrow\uparrow}-\ket{\downarrow\downarrow}}{\sqrt2}.
 \notag
\end{align}
These are orthonormal Bell states.

With the Dirac spinors fixed in Appendix~\ref{app:spinors}, the helicity
spin amplitudes for the vector current have the compact form
\begin{equation}
 \mathcal M(\epsilon)=\mathcal N_0
 \left[
 \epsilon_x\sigma_x+\epsilon_y\sigma_y+\mu\,\epsilon_z\sigma_z
 \right],
\label{eq:amplitude}
\end{equation}
up to an overall complex factor $\mathcal N_0$ and independent local phases.
The result is exact at tree level for the vector-current interaction; the
contributions of other Lorentz structures are discussed in
Sec.~\ref{sec:scope}.
For equal masses, $E_1=E_2=M/2$ and Eq.~\eqref{eq:mu} reduces to
$\mu=2m_f/M$.

Vectorizing Eq.~\eqref{eq:amplitude} gives the qutrit-to-two-qubit map
\begin{equation}
\boxed{
 \mathcal V_\mu
 =\ket{\BellP}\!\bra{x}
 -i\ket{\BellM}\!\bra{y}
 +\mu\ket{\PhiM}\!\bra{z}.}
\label{eq:isometry}
\end{equation}
It has orthogonal output Bell states and singular-value weights
\begin{equation}
 d_\mu=(1,1,\mu),\qquad
 \Tr(\mathcal V_\mu^\dagger\mathcal V_\mu)=2+\mu^2.
\label{eq:singular}
\end{equation}
The map is therefore a \emph{Bell-state demultiplexer}. For a source density
matrix $\rho$, the normalized fermion-pair state is
\begin{equation}
 \varrho_{\rm out}
 =\frac{\mathcal V_\mu\,\rho\,\mathcal V_\mu^\dagger}
 {\Tr(\mathcal V_\mu\,\rho\,\mathcal V_\mu^\dagger)}.
\label{eq:channel}
\end{equation}
The linear map is completely positive and trace decreasing.  It becomes an
isometry only at threshold, $\mu=1$, where
$\mathcal V_1^\dagger\mathcal V_1=I_3$.
The normalized pair state is defined when
$\Tr(\mathcal V_\mu\rho\mathcal V_\mu^\dagger)>0$.  At $\mu=0$ a source with
support only on $\ket{z}$ has zero decay weight in the massless limit and no
final pair state; all entanglement statements below assume a nonvanishing
decay probability.

\begin{figure*}[t]
 \includegraphics[width=\textwidth]{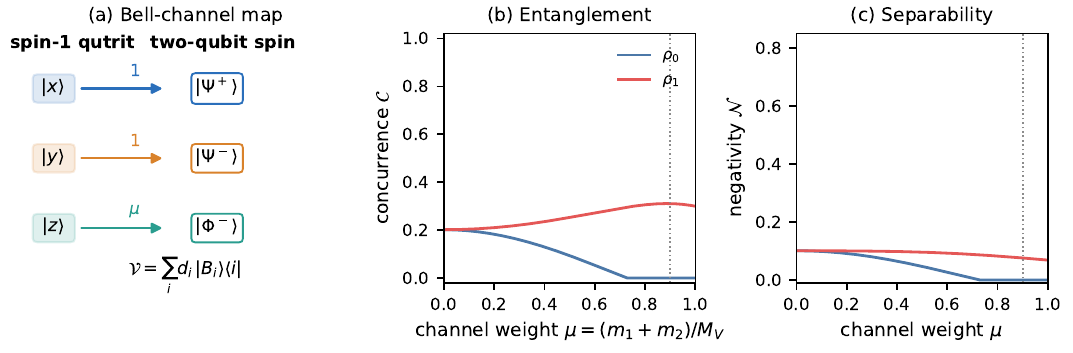}
 \caption{(a) The physical vector-current spin map sends the three Cartesian
 spin-1 modes to three orthogonal Bell channels with weights $(1,1,\mu)$.
 (b),(c) Concurrence and negativity for the two benchmark states $\rho_0$ and
 $\rho_1$ of Eq.~\eqref{eq:benchmark} as functions of $\mu=(m_1+m_2)/M_V$.
 They have exactly the same symmetric qutrit part.
 The dotted vertical marks the benchmark $\mu=0.9$.}
 \label{fig:map}
\end{figure*}

Equation~\eqref{eq:isometry} also classifies pure qutrit states. Writing
$\ket{\psi}=c_x\ket{x}+c_y\ket{y}+c_z\ket{z}$, the pair state is proportional
to
\begin{equation}
 c_x\ket{\BellP}-ic_y\ket{\BellM}+\mu c_z\ket{\PhiM}.
\label{eq:pure-pair}
\end{equation}
The pure-state concurrence is consequently
\begin{equation}
 \mathcal C(\psi)=
 \frac{\left|c_x^2+c_y^2+\mu^2c_z^2\right|}
 {|c_x|^2+|c_y|^2+\mu^2|c_z|^2}.
\label{eq:pure-C}
\end{equation}
Thus a product pair requires the null condition
\begin{equation}
 c_x^2+c_y^2+\mu^2c_z^2=0.
\label{eq:null}
\end{equation}
For example, a circular transverse state
$(c_x,c_y)=(1,i)/\sqrt2$, $c_z=0$ is a product. A longitudinal state
$\ket{z}$, or a linearly transverse qutrit state with complex coefficients
obeying $c_x^2+c_y^2\ne0$, maps to a Bell pair. As $\mu\to1$, the
longitudinal decay is unsuppressed. As $\mu\to0$, the longitudinal channel
switches off; among pure transverse states, circular polarization remains a
product while the other coherent superpositions are entangled.
Figure~\ref{fig:map}
shows the channel and the dependence on $\mu$ for two mixed states introduced
below.

\subsection{Limiting cases and mass transfer}

Equation~\eqref{eq:mu-sum} has several immediate consequences.  At the
two-body threshold, $m_1+m_2\to M$, the longitudinal and transverse weights
coincide.  For a massless final fermion paired with a mass $m$,
$\mu=m/M$; the light fermion removes half of the available mass but leaves a
finite longitudinal channel.  At the opposite extreme, $m_1=m_2\ll M$, the
longitudinal channel is quadratically suppressed,
$\mu\simeq2m_f/M$.

The dependence on the sum rather than on either mass separately is useful
for model diagnostics.  If an interaction changes the mass splitting while
holding $m_1+m_2$ fixed, the tree-level spin map and all spin-summed angular
relations are unchanged.  Kinematic distributions and acceptance can still
change, but the symmetry null space cannot be removed by unequal final
masses alone.  This closes a possible loophole in the equal-mass benchmark
without introducing a second channel parameter.

\section{Spin-summed data and the symmetry null space}

Let $\rho$ be the spin-1 density matrix in the Cartesian basis. Decompose it as
\begin{equation}
 \rho=\rhos+\rhoa,\qquad
 \rhos=\frac{\rho+\rho^T}{2},\qquad
 \rhoa=\frac{\rho-\rho^T}{2}.
\label{eq:decomposition}
\end{equation}
Both parts are Hermitian. In the spin-1 triplet, $\rhos$ contains the scalar
and tensor alignment, while $\rhoa$ encodes vector spin orientation.
For the Cartesian spin generators $\mathbf S$,
\begin{equation}
 \mathbf p=\Tr(\mathbf S\rho),\qquad
 \rhoa=\frac12\,\mathbf p\cdot\mathbf S,
\label{eq:vector-polarization}
\end{equation}
while $\rhos$ carries the traceless quadrupole alignment. Equation
\eqref{eq:decomposition} is the rotational analogue of separating an
antisymmetric vector from a symmetric tensor; the two pieces are invariant
subspaces under simultaneous rotations of source and detector axes.
This decomposition is standard in spin-hydrodynamic descriptions of vector
fields \cite{vectorpolar2025}, but its consequence for bipartite entanglement
is not fixed by the angular data alone.
In the Cartesian basis,
\begin{align}
 S_x&=-i(\ket{y}\bra{z}-\ket{z}\bra{y}),\qquad
 S_y=-i(\ket{z}\bra{x}-\ket{x}\bra{z}),\notag\\
 S_z&=-i(\ket{x}\bra{y}-\ket{y}\bra{x}),
\label{eq:spin-generators}
\end{align}
which gives Eq.~\eqref{eq:vector-polarization} directly.
For $O\in SO(3)$, the kernel satisfies
\begin{equation}
 D_\mu(\hat n;O\rho O^T)=D_\mu(R\hat n;\rho),
\label{eq:rotation-covariance}
\end{equation}
so a change of frame rotates the comparison of tensor alignment and analyzer
axis together. The antisymmetric part is unchanged as an orientation vector
under this orthogonal conjugation, up to the corresponding spatial rotation.

Suppose the two final spin states are not analyzed, as in an angular
distribution measurement. For a decay axis $\hat n$, the squared amplitude
summed over final spins is a real quadratic form. In the frame where $\hat n$
is the local $z$ axis,
\begin{equation}
 D_\mu(\hat n)=O(\hat n)\,
 \operatorname{diag}(1,1,\mu^2)\,O^T(\hat n),
\label{eq:kernel}
\end{equation}
where $O(\hat n)$ rotates the axes. Equivalently,
\begin{equation}
 D_\mu(\hat n)=I-(1-\mu^2)\hat n\hat n^T.
\label{eq:kernel2}
\end{equation}
The unpolarized-daughter angular distribution is
\begin{equation}
 W_\rho(\hat n)
 =\Tr[\rho\,D_\mu(\hat n)].
\label{eq:angular}
\end{equation}
Because $D_\mu(\hat n)$ is real and symmetric,
\begin{equation}
 W_\rho(\hat n)
 =\Tr[\rhos D_\mu(\hat n)]
 =\Tr[\rho^T D_\mu(\hat n)]
 =W_{\rho^T}(\hat n).
\label{eq:blind}
\end{equation}
This identity holds for every decay direction and therefore for every angular
harmonic. It includes the particular combinations called
$\lambda_\theta,\lambda_\phi,\lambda_{\theta\phi}$ in spin-alignment analyses,
but is stronger: even an unlimited spin-summed angular map cannot distinguish
$\rho$ from $\rho^T$.

\begin{quote}
\textbf{Theorem 1.} For the vector-current map
Eq.~\eqref{eq:isometry} with $0\le\mu<1$, the complete set of spin-summed
directional decay probabilities determines exactly $\rhos$ and is blind to
the three-dimensional antisymmetric subspace. If
$\rhos(\rho)=\rhos(\rho')$, then the two source states produce identical
angular data for all analyzer axes, while their fermion-pair concurrences need
not be equal.
\end{quote}

\begin{figure*}[t]
 \includegraphics[width=\textwidth]{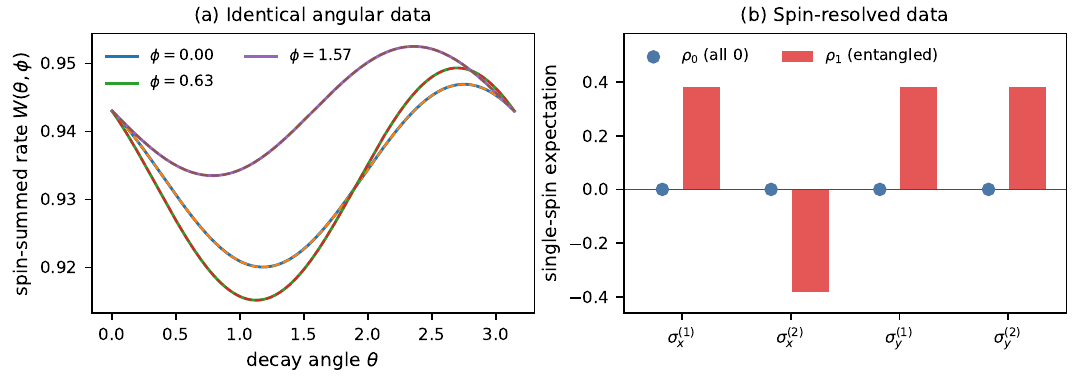}
 \caption{(a) Exact coincidence of the spin-summed decay profiles for
 $\rho_0$ and $\rho_1$ in Eq.~\eqref{eq:benchmark}, for three azimuths at
 $\mu=0.9$. The solid and dashed curves coincide point by point. (b) The first
 spin-resolved data that differ: selected single-spin Pauli expectations in
 the corresponding pair states.}
 \label{fig:blind}
\end{figure*}

The first sentence follows because
$I-(1-\mu^2)\hat n\hat n^T$ for varying $\hat n$ spans the identity and the
five-dimensional symmetric traceless space, whereas the antisymmetric
subspace is orthogonal to both. At threshold, $\mu=1$, the kernel is the
identity and the spin-summed angular distribution is isotropic; the data then
carry even less source information, so the no-go conclusion only strengthens.
The second sentence follows from the counterexample below. In particular, no witness supported solely on the
spin-summed angular moments can certify entanglement for every source in the
same alignment fibre. This statement is weaker than a claim that the two pair
states are locally indistinguishable; they are not, as the explicit
spin-resolved correlations in Fig.~\ref{fig:blind}(b) show.

The null direction is not automatically a null direction of entanglement.
Although source transposition $\rho\mapsto\rho^T$ preserves concurrence under
the real-weight map $\mathcal V_\mu$ in the magic Bell basis, varying the
magnitude or orientation of $\rhoa$ across the alignment fibre can change the
output entanglement. To characterize when alignment data suffice, define for
any observed symmetric matrix $S=\rhos$ the admissible alignment fibre
\begin{equation}
 \mathcal F(S)=\left\{\rho=S+\frac12\,\mathbf p\cdot\mathbf S:\;
 \mathbf p\in\mathbb R^3,\;\rho\succeq 0\right\},
\label{eq:fibre}
\end{equation}
and the extremal compatible concurrences
\begin{equation}
 \begin{aligned}
 C_{\min}(S,\mu)&=\min_{\rho\in\mathcal F(S)}\mathcal C(\varrho_{\rm out}),\\
 C_{\max}(S,\mu)&=\max_{\rho\in\mathcal F(S)}\mathcal C(\varrho_{\rm out}),
 \end{aligned}
\end{equation}
where $d=\Tr(\mathcal V_\mu S\mathcal V_\mu^\dagger)$ is constant across
$\mathcal F(S)$. This partitions alignment data into three exact regimes:
(i) \emph{guaranteed separability} ($C_{\max}=0$), (ii) \emph{separability
ambiguity} ($C_{\min}=0<C_{\max}$), and (iii) \emph{certified entanglement}
($C_{\min}>0$). By the Peres--Horodecki criterion, a separable extension exists
($C_{\min}=0$) if and only if the three-parameter linear matrix inequality
\begin{equation}
 S+\frac12\,\mathbf p\cdot\mathbf S\succeq 0,\qquad
 \left[\mathcal V_\mu\!\left(S+\frac12\,\mathbf p\cdot\mathbf S\right)
 \mathcal V_\mu^\dagger\right]^{\Gamma_2}\succeq 0
\label{eq:lmi}
\end{equation}
is feasible. Infeasibility of Eq.~\eqref{eq:lmi} certifies entanglement from
spin-alignment data alone; for instance, a pure rank-1 alignment
$S=\operatorname{diag}(1,0,0)$ forces $\mathbf p=0$ by positivity and
uniquely certifies $\mathcal C=1$ ($\varrho_{\rm out}=\ket{\BellP}\bra{\BellP}$).
In fact, $C_{\min}(S,\mu)$ admits an exact closed-form spectral formula:

\begin{quote}
\textbf{Theorem 2.} Let $T_\mu=\operatorname{diag}(1,1,\mu)$, $d=\Tr(T_\mu S T_\mu)>0$,
and $B=T_\mu S T_\mu/d$. Across the alignment fibre $\mathcal F(S)$,
\begin{equation}
 C_{\min}(S,\mu)=\mathcal C(\varrho_{\rm out}(S))
 =\max\{0,\,2\lambda_{\max}(B)-1\}.
\label{eq:cmin-exact}
\end{equation}
Thus spin-alignment data alone certify entanglement if and only if
$\lambda_{\max}(B)>1/2$.
\end{quote}

\noindent\emph{Proof.} Since $d$ is constant on $\mathcal F(S)$,
$\varrho_{\rm out}(S)=\frac{1}{2}[\varrho_{\rm out}(\rho)+\varrho_{\rm out}(\rho^T)]$
for every $\rho\in\mathcal F(S)$. By convexity of concurrence and
transpose invariance $\mathcal C(\varrho_{\rm out}(\rho^T))=\mathcal C(\varrho_{\rm out}(\rho))$
in the magic Bell basis,
$\mathcal C(\varrho_{\rm out}(S))\le\mathcal C(\varrho_{\rm out}(\rho))$.
Because $S\in\mathcal F(S)$, the minimum is attained at $\rho=S$. In the
orthonormal Bell basis $\{\ket{\BellP},-i\ket{\BellM},\ket{\PhiM}\}$,
$\varrho_{\rm out}(S)$ is represented by the real symmetric matrix $B$, whose
concurrence is $\max\{0,2\lambda_{\max}(B)-1\}$ \cite{wootters1998}. $\square$

While $C_{\min}(S,\mu)$ is closed-form, $C_{\max}(S,\mu)$ is estimated
numerically via constrained multi-start SLSQP maximization over
$\mathbf p\in\mathbb R^3$ subject to $S+\frac{1}{2}\mathbf p\cdot\mathbf S\succeq 0$
(in \texttt{alignment\_fibre\_bounds}), providing a numerical lower bound on
the true fibre maximum. Whenever $C_{\min}(S,\mu)=0$ while
$C_{\max}(S,\mu)>0$, complete tensor-alignment data $\rhos$ cannot rule out
either separability or entanglement (the theorem concerns full
tensor-alignment information rather than an arbitrary three-parameter fit). We now illustrate this ambiguity both algebraically and in a
collider process.

\section{Separable and entangled states with identical angular data}

Take $\mu=0.9$ and define
\begin{equation}
 \begin{gathered}
 \rho_0=
 \begin{pmatrix}
 0.40&0.05&0.05\\
 0.05&0.30&0.05\\
 0.05&0.05&0.30
 \end{pmatrix},\\
 \rho_1=\rho_0+i
 \begin{pmatrix}
 0&0&0.20\\
 0&0&-0.20\\
 -0.20&0.20&0
 \end{pmatrix},
 \end{gathered}
\label{eq:benchmark}
\end{equation}
with basis order $(x,y,z)$. Both are positive semidefinite: their smallest
eigenvalues are $0.25$ and $0.00744$, respectively. Their symmetric and
antisymmetric parts obey
\begin{equation}
 \rhos(\rho_0)=\rhos(\rho_1),\qquad
 \|\rhoa(\rho_1)\|_F=0.40.
\label{eq:counterexample}
\end{equation}
Equivalently, $\mathbf p(\rho_0)=0$ and
$\mathbf p(\rho_1)=(0.40,0.40,0)$ in the chosen Cartesian frame.
Therefore Eq.~\eqref{eq:blind} gives exactly the same spin-summed angular map
for the two states. In particular, any fit of the conventional
$(\lambda_\theta,\lambda_\phi,\lambda_{\theta\phi})$ form gives identical
parameters for the two ensembles, and the total decay probability is identical.

These matrices are kinematically admissible qutrit density operators; they are
not claimed to be predicted by a specific Standard Model production channel.
The benchmark establishes an identifiability statement: any source model that
populates the same symmetric alignment fibre produces the same angular data.
In an engineered qutrit any such density operator is preparable with an
ancilla and a calibrated state-preparation mapping. In a collider, a
microscopic production calculation must establish that the fibre is
populated; this is an applicability condition of the source model, not an
assumption hidden in the decay theorem.

The pair states are not equivalent. Applying Eq.~\eqref{eq:channel} gives
\begin{equation}
 \mathcal C(\varrho_0)=0,\qquad
 \mathcal C(\varrho_1)=0.31093(1),
\label{eq:counterexample-C}
\end{equation}
and
\begin{equation}
 \mathcal N(\varrho_0)=0,\qquad
 \mathcal N(\varrho_1)=0.075923(1),
\label{eq:counterexample-N}
\end{equation}
where $\mathcal N$ is the positive-partial-transpose (PPT) negativity. For two qubits, negative partial
transpose is necessary and sufficient for entanglement
\cite{peres1996,horodecki1996}. Thus the same angular observation corresponds
to a separable pair in one case and an entangled pair in the other. This
completes the no-go argument: there is no universally valid determination of
pair entanglement from the full spin-summed angular distribution alone.

Equivalently, all $3\times3$ two-spin correlation coefficients
$\langle\sigma_i^{(1)}\sigma_j^{(2)}\rangle$ are identical for the two output
states; only the two local Bloch vectors differ. This is important because
compact concurrence formulas often assume vanishing local polarization. In the
present channel, the vector orientation of the parent qutrit is transferred to
local single-spin coherence, and that coherence must be included in a
separability test.

\begin{table*}[t]
 \centering
 \caption{Compact comparison of the two benchmark source states at
 $\mu=0.9$. The symmetric parts are identical to machine precision.}
 \label{tab:benchmark}
 \begin{tabular}{lccccc}
  \toprule
  state & $\|\rhoa\|_F$ & $\|\mathbf b_1\|$ & $\|\mathbf b_2\|$
  & concurrence & negativity\\
  \midrule
  $\rho_0$ & 0 & 0 & 0 & 0 & 0\\
  $\rho_1$ & 0.40 & 0.53989(1) & 0.53989(1) & 0.31093(1) & 0.075923(1)\\
  \bottomrule
 \end{tabular}
\end{table*}

The numerical zero in Eq.~\eqref{eq:counterexample-C} is much sharper than a
small-parameter cancellation. The entire matrix family
$\rho_1(t)=\rho_0+itA_1$, with $A_1$ the antisymmetric matrix in
Eq.~\eqref{eq:benchmark}, has the same angular map. Both source states remain
positive semidefinite for $|t|<1.0269798$. The pair concurrence is positive for
$t>0.5340573$ and reaches $0.31093(1)$ at the benchmark $t=1$; the
counterexample is therefore a finite family rather than an isolated tuned matrix. Figure
\ref{fig:map} shows the concurrence and negativity as functions of $\mu$.
Notice that at $\mu=0.3756$ (the $\Upsilon(1S)\to\tau^+\tau^-$ mass ratio),
the specific matrix pair in Eq.~\eqref{eq:benchmark} yields two entangled
outputs ($\mathcal C_0=0.1378$, $\mathcal C_1=0.2318$). However, a diagonal
$\Upsilon(1S)$-like alignment fibre $S_{\rm diag}=\operatorname{diag}(0.3,0.3,0.4)$
at the same $\mu=0.3756$ still exhibits full separability ambiguity, spanning
$[C_{\min},C_{\max}]=[0,\,0.0860]$ via Eq.~\eqref{eq:lmi}.

\subsection{Relation to conventional spin tomography}
\label{sec:helicity}

The standard spin-alignment parameters are functions of the spin-summed
angular data. If $(\lambda_\theta,\lambda_\phi,\lambda_{\theta\phi})$ are
obtained by fixing a specified three-element projection of those data, then
Eq.~\eqref{eq:blind} makes their equality for $\rho_0$ and $\rho_1$ exact.
The benchmark states differ only by a coherent longitudinal-transverse
component carried by $\rhoa$, so this is a physical ambiguity rather than a
numerical coincidence.

The observation applies beyond the standard parametrization. If all
decay-daughter spins are summed, the exact angular distribution can be
expanded in the finite scalar and rank-two tensor harmonics
\begin{equation}
 W=a_{00}Y_{00}(\theta,\phi)
 +\sum_{m=-2}^{2}a_{2m}Y_{2m}(\theta,\phi).
\label{eq:harmonics}
\end{equation}
The coefficients $a_{lm}$ determine $\rhos$ but contain no information about
the three-dimensional vector-orientation sector $\rhoa$. Thus neither adding
higher angular harmonics nor measuring a finer angular grid changes the
conclusion: the missing information is not a small coefficient, it is an
independent part of the source density matrix.

\section{Statistical interpretation}

The no-go statement is deterministic.  Establishing that two physical source
ensembles populate the same alignment fibre is a statistical problem.  For
the benchmark pair we therefore distinguish two tasks that are sometimes
conflated.  If both pair states are specified in advance, a fixed product-Pauli
measurement is a finite classical hypothesis test.  Let $P_{aby}$ be the
probability of outcome $y$ in setting $(a,b)$, and $Q_{aby}$ the corresponding
probability under the alternative.  The asymptotic symmetric-error exponent
is
\begin{equation}
 \xi_{\rm Pauli}
 =-\log\min_{0\leq s\leq1}
 \sum_{a,b,y}P_{aby}^{s}Q_{aby}^{1-s}.
 \label{eq:pauli-chernoff}
\end{equation}
For our two benchmark states and nine uniform settings under equal priors,
$\xi_{\rm Pauli}=0.02934$, so the exponential Chernoff upper bound gives
$(P_{\rm I}+P_{\rm II})/2\le\tfrac{1}{2}e^{-N\xi_{\rm Pauli}}\approx 0.005$
at $N\simeq 157$ selected pairs. Direct finite-sample Monte Carlo simulation
of the log-likelihood ratio test at $N=157$ yields Type~I error
$\alpha_{\rm I}=0.0020$ and Type~II error $\beta_{\rm II}=0.0004$ (average
error $0.0012$). This is a classical discrimination bound for two known
hypotheses, not a composite-null entanglement significance.

If the density matrix is unknown, one instead reconstructs it and estimates
concurrence.  This is a harder task with a different error criterion.  The
nonlinear positive-semidefinite (PSD) projection used after linear inversion can bias estimates near
the separable boundary, so a projected concurrence is not by itself a
detection significance.  For the illustrative idealized tomography in
Fig.~\ref{fig:reach}, the median concurrence at $9\times10^3$ selected pairs
is $0.288$ for the entangled benchmark, compared with a true value $0.311$;
the projection has attenuated the central value by about seven percent.  The
finite-shot target therefore refers to the tomography task, not to the
likelihood test of two known states.

Both statements assume that the two ensembles can be prepared or selected.
That assumption is physical: it requires a production model, an engineered
state-preparation map, or an external calibration that populates the desired
alignment fibre.  The decay theorem constrains what can be learned after that
step; it does not assert that every fibre is produced by the Standard Model or
by a particular collider.

\section{Completing the tomography}

The missing information is accessible through the spin state of either final
fermion. A Hermitian qutrit has eight parameters. Product Pauli measurements
in the nine settings $(a,b)=x,y,z$ determine both single-fermion Bloch vectors
and the $3\times3$ spin-correlation matrix. Define
\begin{equation}
 E_{ab}=\langle\sigma_a\otimes\sigma_b\rangle,
\qquad \sigma_0=I.
\label{eq:expectations}
\end{equation}
Linear inversion gives
\begin{equation}
 \varrho_{\rm out}=
 \frac14\sum_{a,b=0}^{3}
 E_{ab}\,\sigma_a\otimes\sigma_b,
\label{eq:pauli-inversion}
\end{equation}
with $b_i=E_{i0}$, $b'_j=E_{0j}$, and $C_{ij}=E_{ij}$ in the standard Bloch
expansion. Positivity projection followed by the Wootters concurrence
\cite{wootters1998} provides a basis-independent entanglement estimate.
Other entanglement witnesses and partial-transpose moments can be used when a
smaller measurement set is sufficient for a model class
\cite{guhne2009}.

The benchmark states already show why spin resolution matters. Their
spin-summed angular data coincide, but the single-fermion correlations satisfy
\begin{equation}
 \langle\sigma_x^{(1)}\rangle
 =\langle\sigma_x^{(2)}\rangle
 =\langle\sigma_y^{(1)}\rangle
 =\langle\sigma_y^{(2)}\rangle=0
\label{eq:sep-singles}
\end{equation}
for $\rho_0$, while the corresponding values are all $0.3818(1)$ in absolute
value for $\rho_1$. These local expectations alone diagnose that the hidden
antisymmetric source component was activated; the full pair matrix is then
used to certify entanglement.

\begin{figure}[t]
 \includegraphics[width=\columnwidth]{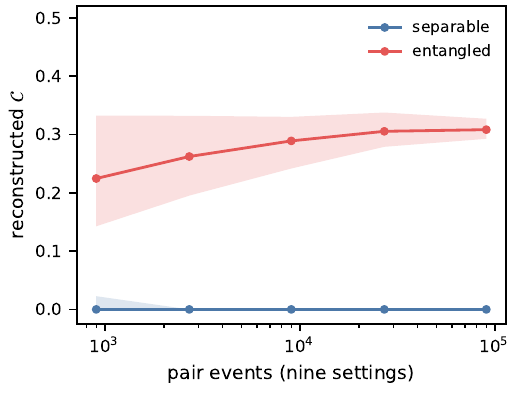}
 \caption{Idealized nine-setting spin tomography of the two benchmark pair
 states. Curves show medians and bands the 16--84 percentile intervals over
 160 simulations. The horizontal axis is the total selected pair sample,
 including all nine settings. At $9\times10^3$ events the entangled benchmark
 reconstruction is positive while the projected separable null remains at
 zero; this is an illustrative tomography target, not a detector
 significance.}
 \label{fig:reach}
\end{figure}

Figure~\ref{fig:reach} quantifies the statistical requirement without a
detector model. We sample the Born probabilities of the nine product-Pauli
settings, linearly reconstruct the $4\times4$ state, project it to the nearest
positive-semidefinite matrix, and compute concurrence. For
$9\times10^3$ selected pair events, the reconstructed concurrence is
$0.288\pm0.045$ for the entangled benchmark and exactly zero for the
separable one in the median. The positivity projection is nonlinear and can
bias estimates near the separable boundary; in particular, it maps noisy
negative eigenvalues to zero. The quoted band is therefore an illustrative
tomographic event-count target, not a frequentist discovery significance for a
particular detector. Appendix~\ref{app:statistics} gives the complementary
fixed-pair likelihood calculation and its exact normalization.

The same completion can be made substantially more efficient by exploiting
the known decay map $\mathcal V_\mu$. Because spin-summed angular data
already fix $\rhos$, only the three components of $\mathbf p$ remain unknown.
Evaluating $\mathbf b_1=\Tr[(\boldsymbol\sigma\otimes I)\varrho_{\rm out}]$
gives the exact diagonal relation
\begin{equation}
 \mathbf b_1 = \frac{1}{d}\operatorname{diag}(\mu,\mu,1)\,\mathbf p,
 \qquad d=\Tr(\mathcal V_\mu\rhos\mathcal V_\mu^\dagger),
\label{eq:minimal-completion}
\end{equation}
with condition number $\max(\mu,\mu^{-1})$ ($1.111$ at $\mu=0.9$, becoming
singular in the massless limit $\mu\to 0$). Measuring only the three
single-fermion Pauli settings $(x,y,z)$—attenuated by a spin-analyzing power
$\alpha\in(0,1]$ as $\langle\sigma_i^{(1)}\rangle_{\rm obs}=\alpha b_{1,i}$—reconstructs $\mathbf p$ directly, conditioned on $\mu>0$ and an
estimated symmetric matrix $S$. To model finite-sample angular uncertainty, we
perform $500$ Monte Carlo replicates at $N=9\times 10^3$ spin-analyzed events
($3\times 10^3$ per axis) together with symmetric Gaussian fluctuations
$\sigma_S=0.008$ on $S$ (matching $N_{\rm ang}\sim 10^4$). For the entangled
benchmark ($\alpha=1.0$), this conditional model-constrained completion yields
median concurrence $0.3080$ ($[0.2508,0.3800]$) with
$\Pr(\mathcal C>0.05)=1.000$, and $0.3179$ ($[0.2428,0.3823]$,
$\Pr(\mathcal C>0.05)=1.000$) at $\alpha=0.7$. Both the separable benchmark $\rho_0$ and a near-PPT-boundary separable state
$S_{\rm bdry}=\operatorname{diag}(0.495,0.495,0.01)$
($\lambda_{\max}(B)=0.4959$) yield $\Pr(\mathcal C>0.05)=0.000$ ($0/500$,
corresponding to a one-sided $95\%$ binomial upper bound of $\approx 0.60\%$)
at both $\alpha=1.0$ and $\alpha=0.7$ (medians $0.0000$ and
$0.0054$--$0.0064$). This
provides a high-efficiency conditional benchmark rather than a composite-null
entanglement test across arbitrary unknown channels.

\subsection{Platforms and experimental logic}

For the vector-current map, the dimensionless control parameter is
$\mu=A_L/A_T$ from Eq.~\eqref{eq:mu}; for equal masses it reduces to
$\mu=2m_f/M_V$. Near threshold $\mu\to1$ and all three Bell channels have
comparable weight, whereas a highly relativistic light pair has $\mu\ll1$
and a suppressed longitudinal channel. As equal-mass kinematic benchmarks,
$J/\psi\to\mu^+\mu^-$ gives $\mu\simeq0.068$, while
$\Upsilon(1S)\to\tau^+\tau^-$ gives $\mu\simeq0.376$. These values specify
the spin map only; the production process determines whether the source has a
nonzero $\rhoa$. The $\Upsilon(1S)\to\tau^+\tau^-$ channel is especially
convenient conceptually because the tau spin can be analyzed through its
sequential weak decays \cite{ehataht2024,fabbmarzola2024}, although a
dedicated acceptance and resolution study would be required.

\begin{table*}[!htbp]
\centering
\caption{Representative kinematic values of the longitudinal channel weight
$\mu=(m_1+m_2)/M_V$ for equal- and unequal-mass vector-current channels.
They specify the decay map, not whether a given production process populates
the antisymmetric qutrit component. Masses are taken from \cite{pdg2024}.}
\label{tab:channels}
\begin{tabular}{lccc}
\toprule
decay & masses [GeV] & $\mu$ & spin analysis\\
\midrule
$J/\psi\to\mu^+\mu^-$ & $0.1057,0.1057$ & $0.0682$ & no self-analyzing decay\\
$\psi(2S)\to\mu^+\mu^-$ & $0.1057,0.1057$ & $0.0573$ & no self-analyzing decay\\
$\Upsilon(1S)\to\tau^+\tau^-$ & $1.7769,1.7769$ & $0.3756$ &
sequential weak decay\\
$Z'\to t\bar t$ ($M_{Z'}=1\,\mathrm{TeV}$) & $172.7,172.7$ & $0.3454$ &
sequential weak decay ($t\to b\ell\nu$)\\
$\gamma^*\to t\bar t$ ($\sqrt{s}=360\,\mathrm{GeV}$) & $172.7,172.7$ & $0.9594$ &
sequential weak decay ($t\to b\ell\nu$)\\
$V\to t\bar c$ ($M_V=250\,\mathrm{GeV}$) & $172.7,1.27$ & $0.6959$ &
top weak decay ($c$ unanalyzed)\\
\bottomrule
\end{tabular}
\end{table*}

In collider and hadronic environments, a nonzero antisymmetric component
$\rhoa\neq 0$ (equivalently, a vector spin orientation $\mathbf p\neq 0$) is
physically permitted whenever production breaks parity or selects a preferred
axial direction. Three concrete mechanisms are directly relevant to current
and future programmes: (i) longitudinally polarized $e^+e^-$ collisions at
linear or circular Higgs/top factories, where beam polarization transfers
directly to $\mathbf p$ of the intermediate $\gamma^*$ or vector resonance;
(ii) noncentral heavy-ion collisions, where global orbital angular momentum
and fluid vorticity induce $\mathbf p\propto\boldsymbol\omega$ perpendicular to
the reaction plane \cite{liangwang2005,vectorpolar2025,star2026}; and
(iii) parity-violating weak production of a vector boson or resonance, such as
top-quark decays or electroweak associated production, even when the subsequent
decay to a fermion pair proceeds through a pure vector coupling.

\begin{figure*}[t]
 \includegraphics[width=\textwidth]{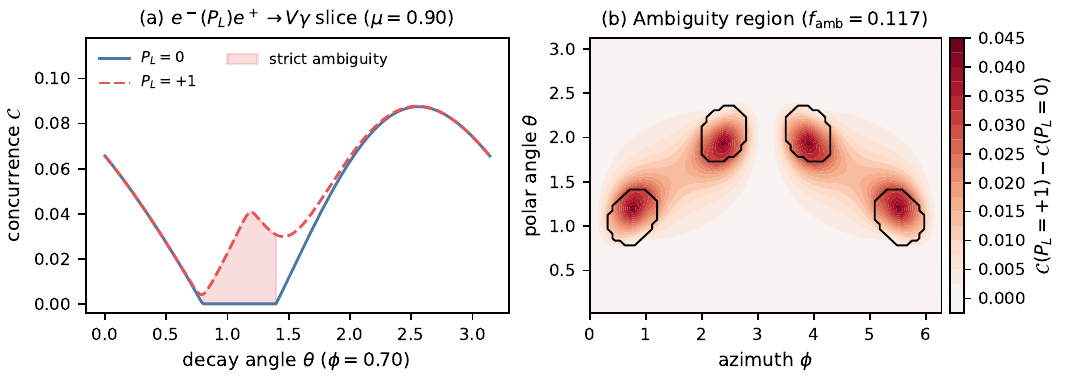}
 \caption{(a) Concurrence along the $\phi=0.70$ slice in tree-level
 $e^-(P_L)e^+\to V\gamma$ ($M_V^2/s=0.5$, $\Theta=\pi/3$, $\mu=0.90$);
 shaded region marks strict separability ambiguity ($\mathcal C(P_L=0)=0$,
 $\mathcal C(P_L=+1)>0$). (b) Two-dimensional ambiguity map
 $\mathcal C(P_L=+1)-\mathcal C(P_L=0)$ over $(\theta,\phi)$, with the
 black contour enclosing $\Omega_{\rm amb}$ ($f_{\rm amb}=0.117$).}
 \label{fig:collider}
\end{figure*}

As an explicit tree-level collider realization of the ambiguity, consider
radiative return $e^-(P_L)e^+\to V+\gamma$ in QED at $M_V^2/s=0.5$ and
production angle $\Theta=\pi/3$ (explicit helicity amplitudes and the
resulting $3\times 3$ density matrices are given in Appendix~\ref{app:qed}).
An unpolarized beam ($P_L=0$) and a right-handed electron beam ($P_L=+1$)
yield identical symmetric parts $\rhos$ (to machine precision) and therefore
identical spin-summed decay angular distributions at every $(\theta,\phi)$,
while $P_L=+1$ generates a large antisymmetric component $\|\rhoa\|_F=0.6794$.
Defining the decay-rate-weighted ambiguity fraction
\begin{equation}
 f_{\rm amb}=\frac{\int_{\Omega_{\rm amb}} W(\Omega)\,d\Omega}
 {\int W(\Omega)\,d\Omega},
\label{eq:famb}
\end{equation}
where $\Omega_{\rm amb}$ is the region with $\mathcal C(P_L=0)<10^{-10}$
(strictly separable within numerical tolerance) and $\mathcal C(P_L=+1)>10^{-4}$,
we obtain $f_{\rm amb}=0.117$ at $\mu=0.90$ (reaching
$\mathcal C(P_L=+1)=0.0424$) and $f_{\rm amb}=0.356$ at $\mu=0.9594$.
Figure~\ref{fig:collider} displays the slice at $\phi=0.70$ and the full
$(\theta,\phi)$ ambiguity map. Thus, a standard tree-level QED production
process populates the alignment-blind entanglement ambiguity without
fine-tuning.

The clean experimental test is a twin-state comparison. Select two calibrated
ensembles with the same $\rhos$ but different $\rhoa$, and first verify that
their spin-summed angular histograms coincide in every analyzer frame. Then
perform spin-resolved pair tomography. A difference in concurrence while the
angular data remain identical is the signature of the hidden sector. If a
microscopic model instead predicts that an angular-only marker follows
$\rhoa$, its decay kernel must be complex or nonsymmetric, and
Eq.~\eqref{eq:kernel} does not apply.

For an engineered implementation, three independently calibrated couplings to
$|\BellP\rangle$, $|\BellM\rangle$, and $|\PhiM\rangle$ realize
Eq.~\eqref{eq:isometry}; in a rotating frame the required interaction has the
form
\begin{equation}
 H_c/\hbar=\Omega_x|\BellP\rangle\bra{x}
 +\Omega_y|\BellM\rangle\bra{y}
 +\Omega_z|\PhiM\rangle\bra{z}+\mathrm{H.c.}
\label{eq:control}
\end{equation}
with independently adjustable complex couplings. Standard qubit rotations and
projective readout provide the required Pauli settings
\cite{james2001,thew2002}. For a collider realization, the practical
bottleneck is spin-analyzing power. Weak sequential decays of top quarks, tau
leptons, and ground-state baryons provide this information in the adjacent
programs cited above. The correct baseline is not another fit to the same
angular data; it is a measurement that retains the final-spin density matrix.

\subsection{Effect of preparation noise}

The counterexample survives a moderate uniform loss of qutrit purity. For
\begin{equation}
 \rho_\epsilon=(1-\epsilon)\rho+\epsilon I/3,
\label{eq:depolarization}
\end{equation}
the entangled benchmark has $\mathcal C>0$ for
$\epsilon<0.2789$. Equality of the two angular distributions survives for
every $\epsilon$, because depolarization adds the same symmetric part to both
states. In this model, improving the angular statistics cannot repair the
missing information; only a spin-resolved measurement or a validated
production model can. This is the operational distinction between
environment-induced loss of phase information and selection of a system
observable \cite{zurek2003,schlosshauer2005}.

Similarly, realistic collider analyses integrate over finite angular bins
$B$ in a fixed parent spin frame rather than conditioning on an exact decay
axis $\hat n$. Under a spatial rotation $O(\Omega)\in\mathrm{SO}(3)$ with
$\mathrm{SU}(2)$ lift $U(\Omega)$ satisfying
$U(\Omega)\sigma_i U^\dagger(\Omega)=\sum_j O_{ji}(\Omega)\sigma_j$, the
row-wise vectorization identity
$\operatorname{vec}(U M U^\dagger)=(U\otimes U^*)\operatorname{vec}(M)$
implies that the local two-qubit state $\varrho(\Omega)$ transforms back to
the fixed parent frame as
$[U(\Omega)\otimes U^*(\Omega)]\,\varrho(\Omega)\,[U(\Omega)\otimes U^*(\Omega)]^\dagger$.
Because concurrence is convex, $\mathcal C(\bar\varrho_B)$ of the
rate-weighted bin average $\bar\varrho_B$ is diluted relative to fixed-axis
values, yet the ambiguity persists: integrating Eqs.~\eqref{eq:benchmark} over
$\theta\in[\pi/3,2\pi/3]$ and $\phi\in[0,\pi/4]$ at $\mu=0.9$ via $32$-point
Gauss--Legendre quadrature yields identical binned spin-summed rates while
giving $\mathcal C(\bar\varrho_B(\rho_0))=0$ and
$\mathcal C(\bar\varrho_B(\rho_1))=0.25693$.

\section{Discussion and scope}
\label{sec:scope}

The exact statement proved here is limited to the tree-level vector-current
spin map in Eq.~\eqref{eq:amplitude}; it holds for elementary final fermions of
arbitrary masses. Axial-vector or tensor interactions, finite-width
interference, radiative corrections, composite form factors, and background
can populate additional entries of the two-qubit density matrix. Explicitly,
replacing $\gamma^\mu$ by $\gamma^\mu(g_V+g_A\gamma_5)$ in the rest-frame
amplitude yields the general spin-summed decay kernel
\begin{equation}
 D(\hat n)=a\,I+b\,\hat n\hat n^T+i c\,[\hat n]_\times,
\label{eq:va-kernel}
\end{equation}
where $[\hat n]_\times\mathbf v=\hat n\times\mathbf v$ and, in the spinor
normalization $u^\dagger u=E_1$, $v^\dagger v=E_2$ of Appendix~\ref{app:spinors}
with $E_{1,2}$ and $|\mathbf p|$ from Eq.~\eqref{eq:mu},
\begin{equation}
 \begin{aligned}
 a&=|g_V|^2(E_1E_2+m_1m_2+|\mathbf p|^2)\\
  &\quad +|g_A|^2(E_1E_2-m_1m_2+|\mathbf p|^2),\\
 b&=-2\big(|g_V|^2+|g_A|^2\big)|\mathbf p|^2,\\
 c&=-2\,\mathrm{Re}(g_V g_A^*)\,M|\mathbf p|.
 \end{aligned}
\label{eq:va-coeff}
\end{equation}
Thus both pure vector ($g_A=0$) and pure axial-vector ($g_V=0$) currents give
$c=0$ and a real symmetric kernel, preserving exact blindness to the
three-dimensional $\rhoa$ sector (accessible rank $5$ for $b\neq 0,c=0$, or
$0$ at threshold $|\mathbf p|=0$ where $b=c=0$). Conversely, parity-violating
$V$--$A$ interference ($c\neq 0$) exposes $\mathbf p\cdot\hat n$ in the
angular distribution, yielding full eight-parameter identifiability whenever
$|\mathbf p|>0$ (so $b\neq 0,c\neq 0$; the case $b=0,c\neq 0$ does not occur
for nonzero couplings), though the Fisher information for $\rhoa$ scales as
$c^2$ and degrades rapidly for small parity violation. A general experiment
must therefore use the interaction-specific decay matrix rather than assume
Eq.~\eqref{eq:kernel}.

The result also clarifies a common shorthand. A small longitudinal fraction
does not imply a separable pair, and a large transverse polarization does not
imply an entangled one. For a pure qutrit state the exact criterion is
Eq.~\eqref{eq:null}. For mixed states, entanglement depends on the complete
matrix and should be evaluated by a separability test, not by an alignment
parameter alone.

This distinction is especially important when a symmetry sets the vector
orientation to zero. In that case the antisymmetric ambiguity is absent by
construction, and an angular analysis may become sufficient \emph{after} the
symmetry has been independently justified. The no-go statement concerns a
model-independent inference from data: a symmetry that is assumed rather than
tested cannot eliminate a null direction of the measurement map.

There are several immediate applications. At high-energy colliders, the
spin-resolved map can be embedded in existing vector-boson and vector-meson
Monte Carlo chains once their polarization and decay-matrix conventions are
matched. In engineered spin systems, Eq.~\eqref{eq:isometry} is a simple
three-mode Bell synthesizer whose input tomography must include both the
symmetric tensor and the vector orientation. In both settings the decisive
question is the same: was the antisymmetric qutrit information measured,
modeled, or silently discarded?

Unpolarized backgrounds dilute both concurrence and negativity but do not
create the antisymmetric ambiguity; they must be subtracted or included in a
global likelihood before applying Eq.~\eqref{eq:channel}. Nonresonant
amplitudes that bypass the resonant spin-1 intermediate state change the
four-fermion density matrix at the amplitude level, so their interference with
the resonant term also has to be modeled explicitly.

The theorem has an operational signature. For a source model that populates
the same alignment fibre in two ways, the spin-summed angular distributions
must agree while a spin-resolved observable may differ. The fixed-pair
Chernoff count fixes the information cost of that comparison, and the
tomography curve shows how the required observable can be reconstructed.
Detector-specific response matrices are the next step for a particular
experiment; they do not alter the identifiability theorem.

\section*{Data availability}
The complete NumPy implementation, test suite, benchmark matrices,
figure-generation scripts, and regression tests are archived in Zenodo at DOI
\href{https://doi.org/10.5281/zenodo.24143718}{10.5281/zenodo.24143718}.
No experimental or proprietary data were used.

\section*{Author contributions}
C.C. and Y.P. conceived and designed the study.  C.C. performed the numerical
checks and prepared the figures.  Y.P. supervised the project.  Both authors
derived and verified the result and wrote the manuscript.

\section*{Ethics declaration}
This theoretical study does not involve human participants, animals, or
personal data.

\section*{Conflict of interest}
The authors declare no competing interests.

\section*{Funding}
No external funding supported this work.

\section*{Use of generative AI}
Generative AI tools were used for language editing and implementation
assistance. The authors checked the derivation, code, references, and all
reported results.

\section*{Acknowledgments}
The authors thank the developers of NumPy and Matplotlib for the open-source
numerical infrastructure used in this work.

\appendix
\section{Dirac amplitudes}
\label{app:spinors}

We use the Dirac representation
\begin{equation}
 \gamma^0=
 \begin{pmatrix}I&0\\0&-I\end{pmatrix},\qquad
 \gamma^i=
 \begin{pmatrix}0&\sigma_i\\-\sigma_i&0\end{pmatrix}.
\end{equation}
For $p=(E_1,0,0,k)$ and $q=(E_2,0,0,-k)$, with
$k=\sqrt{E_1^2-m_1^2}$, choose normalized spinors
\begin{align}
 u_\uparrow&=\frac{1}{\sqrt2}
 (\sqrt{E_1+m_1},0,\sqrt{E_1-m_1},0)^T,\notag\\
 u_\downarrow&=\frac{1}{\sqrt2}
 (0,\sqrt{E_1+m_1},0,-\sqrt{E_1-m_1})^T,\\
 v_\uparrow&=\frac{1}{\sqrt2}
 (-\sqrt{E_2-m_2},0,\sqrt{E_2+m_2},0)^T,\notag\\
 v_\downarrow&=\frac{1}{\sqrt2}
 (0,\sqrt{E_2-m_2},0,\sqrt{E_2+m_2})^T.\notag
\end{align}
They satisfy $(\not p-m_1)u=0$ and $(\not q+m_2)v=0$. Direct substitution
in
\begin{equation}
 \mathcal M_{rs}(\epsilon)
 =\bar u_r(p)\not\epsilon\,v_s(q)
\end{equation}
gives the unnormalized current matrices
\begin{align}
 \mathcal M_x&=A_T\,\sigma_x,\qquad
 \mathcal M_y=A_T\,\sigma_y,\qquad
 \mathcal M_z=A_L\,\sigma_z.
\end{align}
Writing the common normalization as $\mathcal N_0$ and dividing the three
matrices by $A_T$ gives Eq.~\eqref{eq:amplitude}.
The phases of the three Pauli matrices can be changed by independent final-spin
rotations; the singular values and therefore all entanglement measures are
invariant.

For completeness, define
\begin{equation}
 K^2=\frac{(M-m_1+m_2)(M+m_1-m_2)}{4M^2}.
\end{equation}
The two products under the square roots factor as
\begin{align}
 (E_1+m_1)(E_2+m_2)&=(M+m_1+m_2)^2K^2,\\
 (E_1-m_1)(E_2-m_2)&=(M-m_1-m_2)^2K^2.
\end{align}
Since the decay is open, $M>m_1+m_2$, and therefore
\begin{equation}
 \frac{A_L}{A_T}
 =\frac{(M+m_1+m_2)-(M-m_1-m_2)}
 {(M+m_1+m_2)+(M-m_1-m_2)}
 =\frac{m_1+m_2}{M}.
\end{equation}

\section{Concurrence and PPT tests}

For a two-qubit density matrix $\varrho$, define
\begin{equation}
 \widetilde\varrho
 =(\sigma_2\otimes\sigma_2)\varrho^*
 (\sigma_2\otimes\sigma_2).
\end{equation}
The concurrence is
\begin{equation}
 \mathcal C(\varrho)=\max\{0,r_1-r_2-r_3-r_4\},
\end{equation}
where $r_i$ are the decreasing square roots of the eigenvalues of
$\varrho\widetilde\varrho$ \cite{wootters1998}. The negativity is
\begin{equation}
 \mathcal N(\varrho)=
 \frac{\|\varrho^{\Gamma_2}\|_1-1}{2},
\end{equation}
with $\Gamma_2$ partial transposition. For the $2\otimes2$ systems used here,
$\mathcal N=0$ is equivalently separability
\cite{peres1996,horodecki1996}.
For the $\rho_0$ benchmark at $\mu=0.9$, the four eigenvalues of the partially
transposed output are
\begin{equation}
 (0.03477,\;0.19493,\;0.27031,\;0.5000),
\end{equation}
establishing separability directly. For $\rho_1$, one eigenvalue becomes
$-0.075923(1)$, while the Wootters concurrence is $0.31093(1)$.

\section{Identical angular distributions}

For any qutrit density matrix define
\begin{equation}
 \Delta W_{\varrho}(\hat n)
 =\Tr\{\rhoa[I-(1-\mu^2)\hat n\hat n^T]\}.
\end{equation}
Each matrix element of the real symmetric kernel is real, so its trace against
the Hermitian, purely imaginary, antisymmetric $\rhoa$ vanishes identically.
This is the angular
null-space theorem used in the main text. It is independent of the number of
angular harmonics retained and does not rely on a small-parameter expansion.

\section{Fixed-pair Pauli likelihood}
\label{app:statistics}

For the nine settings $(a,b)\in\{x,y,z\}^2$ and four outcomes
$y\in\{(-,-),(-,+),(+,-),(+,+)\}$, the normalized event probabilities are
\begin{equation}
 P_{aby}=\frac{1}{9}
 \Tr[\varrho\,
 \Pi_a^{(y_1)}\!\otimes\Pi_b^{(y_2)}],
\end{equation}
with the appropriate sign in each projector.  The alternative distribution
$Q_{aby}$ is defined identically for the second benchmark.  For independent
events and equal setting weights, the Chernoff exponent is
\begin{equation}
 \xi=-\log\min_{0\le s\le1}
 \sum_{a,b,y}P_{aby}^{s}Q_{aby}^{1-s}.
\end{equation}
The numerical value quoted in the text is obtained by a one-dimensional
bounded minimization over $s$; no Gaussian approximation is applied.  The
factor $1/9$ is essential: without it the exponent is shifted by a
setting-count constant and the event number is not normalized.

The one-percent event estimate is
$M_{0.01}=\log(100)/\xi$.  It answers a yes/no question between two fixed
density matrices.  A tomography experiment estimates the matrix first and
therefore has a different, generally larger, sample requirement.
Equation~\eqref{eq:pauli-chernoff} in the main text is the same expression
written with a compact outcome label.

\section{Source covariance and realizability}
\label{app:source}

Under a real spatial rotation $O\in SO(3)$, the qutrit state transforms as
$\rho'=O\rho O^T$.  The symmetric and antisymmetric parts transform in the
same representation,
\begin{equation}
 \rho'_{\rm S}=O\rho_{\rm S}O^T,\qquad
 \rho'_{\rm A}=O\rho_{\rm A}O^T,
\end{equation}
and the vector orientation is the corresponding axial vector.  The equality
of the two angular profiles is preserved after rotating the detector axis
together with the source.

The benchmark source matrices have eigenvalues
\begin{equation}
 {\rm spec}(\rho_0)=(0.250,0.300,0.450),
\end{equation}
\begin{equation}
 {\rm spec}(\rho_1)=(0.00744,0.39054,0.60201).
\end{equation}
Positive semidefiniteness is therefore exact to the stated numerical
precision.  Any eigendecomposition provides a mixture realization in a
quantum device.  In a collider, the corresponding preparation problem is the
separate dynamical question of whether a production process populates the
same alignment fibre; the decay kernel itself cannot answer that question.

For an engineered qutrit, write
\(\rho=\sum_i p_i|u_i\rangle\langle u_i|\).  With one ancilla prepared as
\(\sum_i\sqrt{p_i}|i\rangle_A\), a unitary acting on
\(|0\rangle_S|0\rangle_A\) produces
\(\sum_i\sqrt{p_i}|u_i\rangle_S|i\rangle_A\); tracing the ancilla realizes
the benchmark state exactly.  This gives the source ambiguity a concrete
quantum-information realization without using the decay channel itself.

\section{Polarized radiative-return production}
\label{app:qed}

For $e^-(p_1)e^+(p_2)\to V(q,\epsilon_V)+\gamma(k,\epsilon_\gamma)$ at
center-of-mass energy $\sqrt{s}=2E$ and $r=M_V^2/s\in(0,1)$, define
$E_V=E(1+r)$ and $|\mathbf k|=|\mathbf q|=E(1-r)$. With incoming momenta
$p_{1,2}=(E,0,0,\pm E)$ and outgoing photon momentum
$k=|\mathbf k|(1,\sin\Theta,0,\cos\Theta)$, the tree-level $t$- and
$u$-channel QED amplitude for vector polarization $\epsilon_V^{(i)}$ is
\begin{equation}
 \mathcal M_{i,\gamma}
 =\bar v(p_2)\!\left[
 \frac{\not\!\epsilon_V^{(i)}(\not\!p_1-\not\!k)\not\!\epsilon_\gamma}{(p_1-k)^2}
 +\frac{\not\!\epsilon_\gamma(\not\!p_1-\not\!q)\not\!\epsilon_V^{(i)}}{(p_1-q)^2}
 \right]\!u(p_1).
\end{equation}
In the $V$ rest frame boosted along $\hat{\mathbf q}$, the transverse
polarizations are $\epsilon_V^{(1)}=(0,\cos\Theta,0,-\sin\Theta)$ and
$\epsilon_V^{(2)}=(0,0,1,0)$, while the longitudinal mode is
$\epsilon_V^{(3)}=(|\mathbf k|/M_V,-(E_V/M_V)\sin\Theta,0,-(E_V/M_V)\cos\Theta)$.
Summing over $\epsilon_\gamma$ and tracing against the chiral projectors
$\frac{1}{2}(1\pm\gamma_5)$ for $r=0.5$ and $\Theta=\pi/3$ yields the
unpolarized ($P_L=0$) and right-handed ($P_L=+1$) Cartesian density matrices
\begin{equation}
 \begin{aligned}
 \rhos&=
 \begin{pmatrix}
  0.17568 & 0 & -0.19861\\
  0 & 0.50000 & 0\\
  -0.19861 & 0 & 0.32432
 \end{pmatrix},\\
 \rhoa(P_L=+1)&=i
 \begin{pmatrix}
  0 & -0.27027 & 0\\
  0.27027 & 0 & -0.39721\\
  0 & 0.39721 & 0
 \end{pmatrix},
 \end{aligned}
\label{eq:qed-matrices}
\end{equation}
which satisfy $\rhos(P_L=+1)=\rhos(P_L=0)$ identically while
$\|\rhoa(P_L=+1)\|_F=0.6794$.

\section{Reproducibility}

All numerical values quoted here are produced by
\texttt{source/spin1\_entanglement.py}. The 18-test suite in
\texttt{tests/test\_spin1\_entanglement.py} verifies the Dirac channel weights,
positivity, Bell-state purity, the exact angular identity, the benchmark
concurrence, the closed-form bound \texttt{closed\_form\_cmin}, the
SLSQP maximization \texttt{alignment\_fibre\_bounds}, the QED helicity
matrices \texttt{polarized\_ee\_vgamma\_states}, the $U\otimes U^*$ binned
state \texttt{binned\_pair\_state}, and the $V$--$A$ kernel
\texttt{dirac\_va\_decay\_kernel}. Figures~\ref{fig:map}--\ref{fig:collider}
are generated deterministically by \texttt{source/make\_figures.py}.

\bibliographystyle{unsrt}
\bibliography{references}

\end{document}